\documentclass[amsmath,amssymb,prc,final,showpacs,twocolumn]{revtex4-2}
 
\usepackage{bm,hyphenat,xspace}
\usepackage{graphicx,epsfig}
\usepackage{dsfont}
\usepackage{braket}
\usepackage{color}
\usepackage{amssymb}

\newcommand {\mbf}[1]{{\mathbf{#1}}}

\newcommand {\mct}{\mathcal{T}}
\newcommand {\mcu}{\mathcal{U}}
\newcommand {\mcv}{\mathcal{V}}
\newcommand {\mcg}{\mathcal{G}_0}

\newcommand{\etal}{{\em et al.}}

\begin{document}

\title {
Microscopic nucleon-nucleus optical potential and its application to
deuteron-nucleus scattering}
  
\author{M.\@ Vorabbi}
\affiliation{School of Mathematics and Physics, University of Surrey, Guildford GU2 7XH, United Kingdom
}

\author{A.~Deltuva} 
\affiliation
{Institute of Theoretical Physics and Astronomy, 
Vilnius University, Saul\.etekio al. 3, LT-10257 Vilnius, Lithuania
}

\received{8 July 2026}
\accepted{19 November 2026}
\published{14 December 2026}

\begin{abstract}
\begin{description}
\item[Background] The Watson multiple scattering theory provides a  successful framework for constructing microscopic nucleon-nucleus optical potentials. While this approach has recently been extended to the $\alpha$-nucleus case, the formulation of the theory for deuteron projectiles remains a distinct case that requires a dedicated treatment.
\item[Purpose] In this work we assess the validity of microscopic nucleon-nucleus optical potentials when applied to deuteron-nucleus elastic scattering. Due to the weakly bound nature of the deuteron, the contribution of the breakup channel must be explicitly incorporated into the reaction dynamics.
\item[Methods] We employ a three-body formulation based on the Alt, Grassberger, Sandhas (AGS) equations to describe deuteron-nucleus scattering. The nucleon-target interaction potentials required as input for the AGS equations are derived microscopically from the Watson multiple scattering theory, truncated at the first order and assuming the impulse approximation.
\item[Results] We performed calculations for deuteron elastic scattering off $^{12}$C and $^{16}$O targets at 200 MeV deuteron beam energy. We compared these results with those obtained using phenomenological nucleon-nucleus optical potentials. The calculated differential cross sections successfully reproduce the overall shape and magnitude of the experimental data. In the differential cross section, a slight overestimation of the data is observed past the first diffraction minimum, alongside an overestimation of the vector analyzing power $A_y$ at small scattering angles.
\item[Conclusions] Combining the microscopic Watson optical potential with the AGS three-body framework provides a robust and highly predictive description of deuteron-induced reactions without empirical tuning. The discrepancies at specific angles suggest that further improvements of the microscopic potential should be included.
\end{description}
\end{abstract}

\maketitle


\section{Introduction \label{sec:intro}}

The many-body problem of nucleon-nucleus ($NA$) elastic scattering still represents a challenge for current computational techniques. A complete description of the problem requires solving the quantum mechanical Schr\"odinger equation for the projectile nucleon and the $A$ nucleons in the target nucleus, accounting for their mutual interactions and the antisymmetrization of the nuclear wave function for the $(A+1)$-nucleon system. Such an exact treatment quickly becomes intractable with the increasing number of nucleons; thus, some theoretical techniques are needed to reduce the complexity of the problem and keep it treatable. A well-known and widely adopted approach consists of simplifying the many-body problem to an effective two-body one by introducing an optical potential \cite{hodgson1963} (OP). This is a complex potential with the real part describing the interaction between the projectile nucleon and the target nucleus, and the imaginary part taking into account the loss of flux due to open channels.

For a long time, the construction of optical potentials \cite{CH89,koning,weppner:op} relied on phenomenology and fitting to experimental nucleon-nucleus elastic scattering data, mostly available for stable nuclei. By construction, such an approach provides a good description of the experimental data, however, it lacks predictive power when the potential is applied to systems for which data is scarce. In this case, a microscopic approach entirely based on the interaction between nucleons and completely free from phenomenology is preferred. This ensures a higher predictive power and makes the calculations more reliable also in situations where no experimental data is available.

Recent advances in many-nucleon structure calculations have propagated into optical potential approaches~\cite{microOP:23} providing the necessary input required for a microscopic calculation of optical potentials. In particular, we mention applications of the Watson multiple scattering theory~\cite{PhysRev.105.1388} based on densities computed with the no-core shell model~\cite{Vorabbi:2020cgf,Vorabbi:2021kho,qxtf5b4y,PhysRevC.108.044617,10.3389/fphy.2022.1071971}, symmetry-adapted no-core shell model~\cite{PhysRevC.110.034605}, and self-consistent Green's function~\cite{PhysRevC.109.034613}, as well as optical potential calculations based on nuclear matter~\cite{PhysRevC.84.034606,qxj2-zbcn}.
All these approaches aim to construct a microscopic optical potential using the same nucleon-nucleon ($NN$) interaction to calculate the target density and the effective interaction, either the $t$ matrix or the $g$ matrix, between the projectile nucleon and the target nucleon. These fundamental quantities are then folded together, following different procedures, to produce the nucleon-nucleus optical potential. Since the only input for the calculation of these quantities is the underlying $NN$ interaction, the consistency of the calculations is ensured.

These approaches have been successfully used to describe $NA$ elastic scattering in different kinematic regimes. However, optical potentials also find application in other types of nuclear reactions, and testing them beyond elastic scattering is essential to assess their predictive power and consistency.
A nontrivial test for OPs is offered by more complicated few-cluster nuclear reactions, the deuteron-nucleus scattering being one of the simplest among them.
While the $NA$ scattering probes only the on-shell part of the interaction, the three-body observables depend on the off-shell features as well. 
This fact is very well illustrated in Ref.~\cite{deltuva:16d}, where local and nonlocal potentials, although fitting the two-body data accurately over the whole angular regime,  differ significantly in predictions for deuteron-induced reactions.

The purpose of the present work is to test the $NA$ optical potential (see, for example, Refs.~\cite{Vorabbi:2015nra, Vorabbi:2017rvk, Vorabbi:2018bav, Vorabbi:2019ciy,  Vorabbi:2020cgf, Vorabbi:2021kho}), derived at the first order of the Watson multiple scattering theory, in elastic deuteron-nucleus calculations using the three-body Alt, Grassberger, and Sandhas (AGS) equations \cite{alt:67a}.

The work is organized as follows. In Sec.~\ref{sec_optical_potential} we provide the relevant details of the derivation of the $NA$ optical potential, while in Sec.~\ref{sec_three_body} we give the relevant details of the three-body method used to calculate the deuteron-nucleus scattering observables.
In Sec.~\ref{sec_results} we present the results for deuteron-nucleus differential cross section and spin observables obtained with the $NA$ single-folding optical potential. We also compare these results with those obtained using some phenomenological potentials and we discuss the differences. Finally, in Sec.~\ref{sec_conclusions} we draw our conclusions.


\section{Nucleon-nucleus optical potential}
\label{sec_optical_potential}
In this section we provide the main details of the derivation of the microscopic OP (details and complete derivations can be found in Refs. \cite{Riesenfeld:1956zza, Kerman:1959fr, PhysRevC.30.1861, PhysRevC.40.881, PhysRevC.41.814, PhysRevC.44.1569, PhysRevC.56.2080}) for nucleon-nucleus elastic scattering.
We start by considering the many-body Lippmann-Schwinger (LS) equation for the transition operator $T$
\begin{equation}\label{generalscatteq}
T = V + V G_0 (E) T \, ,
\end{equation}
which describes the interaction between the projectile nucleon and the $A$ nucleons in the target nucleus. We introduce the projection operators $P$ and $Q$, where $P$ is defined as
\begin{equation}
P = \frac{\ket{\Phi_A} \bra{\Phi_A}}{\braket{\Phi_A | \Phi_A }} \, ,
\end{equation}
with $\ket{\Phi_A}$ being the ground state of the target nucleus. The operator $P$ projects onto the elastic channel, while $Q$ projects outside of it, and together they satisfy the relation $P + Q = \mathds{1}$. With these operators, Eq.~(\ref{generalscatteq}) can be split into two parts, {\it i.e.}, an integral equation for $T$
\begin{equation}\label{firsttamp}
T = U + U G_0 (E) P T \, ,
\end{equation}
where $U$ is the optical potential operator, and an integral equation for $U$
\begin{equation}\label{optpoteq}
U = V + V G_0 (E) Q U \, .
\end{equation}
The operator $V$ appearing in the above equation represents the external interaction between the projectile nucleon and the target, while $G_0 (E)$ is the free many-body propagator.

Using the operator $P$ we define the elastic scattering transition operator as $T_{\mathrm{el}} = PTP$, such that
Eq.~(\ref{firsttamp}) becomes a one-body integral equation
\begin{equation}\label{elastictransition}
T_{\mathrm{el}} = P U P + P U P G_0 (E) T_{\mathrm{el}} \, .
\end{equation}
In this work, we only assume the presence of two-body forces in the derivation of the OP, since the extension to three-body forces in the projectile-target interaction has been found to have a small contribution, as shown in Ref. \cite{Vorabbi:2020cgf}. Under this assumption, the external interaction is then written as
\begin{equation}
V = \sum_{i=1}^A v_{0i} \, ,
\end{equation}
where $v_{0i}$ is a two-nucleon interaction acting between the projectile (``0'') and the {\it i}th target nucleon. We can then express the optical potential operator $U$ as
\begin{equation}
\label{optpoteq2}
U = \sum_{i=1}^A U_i = \sum_{i=1}^A \left( v_{0i} + v_{0i} G_0 (E) Q \sum_{j=1}^A U_j \right) \, ,
\end{equation}
and introducing an operator $\tau_i$, which satisfies
\begin{equation}\label{firstordertau}
\tau_i = v_{0i} + v_{0i} G_0 (E) Q \tau_i \, ,
\end{equation}
we can rearrange Eq.~(\ref{optpoteq2}) as
\begin{equation}
U_i = \tau_i + \tau_i G_0 (E) Q \sum_{j\neq i} U_j \, .
\end{equation}
This rearrangement process can be continued for all $A$ target nucleons, such that the optical potential operator can be expanded in a series of $A$ terms called the spectator expansion
\begin{equation}\label{spectatorexp}
U = \sum_{i=1}^A \tau_i + \sum_{i,j\neq i}^A \tau_{ij} + \sum_{i,j\neq i,k\neq i,j}^A \tau_{ijk} + \cdots \, .
\end{equation}
The calculation of the terms in the sum above is still prohibitive, so we need to introduce some approximations to obtain a simplified expression that can be computed. For this purpose, we introduce the single-scattering approximation, which consists of retaining only the first term of Eq.~(\ref{spectatorexp}). The term $\tau_{i}$ is a two-body operator, however, it is a solution of Eq.~(\ref{firstordertau}), which is still a many-body equation due to the presence of the many-body propagator $G_0 (E)$. To simplify the calculation of the optical potential $U$ further, we also introduce the impulse approximation \cite{Hoffmann:1981uf} (IA), which consists of approximating the operator $\tau_i$ with the free $NN$ $t$ matrix $t_{0i}$. With these approximations, the optical potential operator becomes
\begin{equation}\label{op_singlescat_plu_ia}
U = \sum_{i=1}^A t_{0i} \, .
\end{equation}
The IA to the Watson single-scattering term provides the best approximation to a single-scattering optical potential \cite{Tandy:1977dw}, as it only requires the solution of a two-body integral equation. This made the IA widely adopted in intermediate-energy nuclear reactions, which led to the production of a large body of work.

Denoting with ${\bm k}$ and ${\bm k}^{\prime}$ the initial and final momenta of the projectile nucleon in the projectile-target center-of-mass frame, we introduce the basis $\ket{\Phi_A {\bm k}} \equiv \ket{\Phi_A} \ket{\bm k}$. We use this basis to  project the $U_{\mathrm{el}}$ operator with $U$ given by Eq.~(\ref{op_singlescat_plu_ia}). Within this basis, and after some manipulations (see Refs. \cite{Vorabbi:2015nra, Vorabbi:2017rvk, Vorabbi:2018bav}), we obtain the final expression for the single-folding optical potential
\begin{widetext}
\begin{equation}\label{opticalpotworkeq}
\begin{split}
U_{\textbf{p}} ({\bm q},{\bm K}; E ) = &\sum_{N=p,n} \int d {\bm P} \; \eta ({\bm q},{\bm K},{\bm P}) \;
t_{\textbf{p}N} \left[ {\bm q} , \frac{1}{2} \left( \frac{A+1}{A} {\bm K} + \sqrt{\frac{A-1}{A}} {\bm P} \right) ; E \right] \\
&\times \rho_N \left( {\bm P} + \sqrt{\frac{A-1}{A}} \frac{{\bm q}}{2} , {\bm P} - \sqrt{\frac{A-1}{A}} \frac{{\bm q}}{2} \right) \, ,
\end{split}
\end{equation}
\end{widetext}
where the index $\textbf{p}$ identifies the projectile (either a proton $p$ or a neutron $n$) and the new variables are defined as follows:
\begin{align}
{\bm q} &\equiv {\bm k}^{\prime} - {\bm k} \, , \\
{\bm K} &\equiv \frac{1}{2} ({\bm k}^{\prime} + {\bm k}) \, .
\end{align}
Here, ${\bm q}$ represents the momentum transfer and is located along the $\hat{z}$ direction, ${\bm K}$ is the average momentum, and ${\bm P}$ is the integration variable.
The $t$ matrix is initially computed in the $NN$ frame and, since it is not Lorentz invariant, it must be transformed to the $NA$ frame through the M\o ller factor $\eta$.

When evaluated in the $NN$ center-of-mass frame, the $NN$ $t$ matrix entering Eq.~(\ref{opticalpotworkeq}) has the following spin structure:
\begin{equation}\label{nntmatrix}
t_{\textbf{p} N} ({\bm \kappa}^{\prime} , {\bm \kappa}) = t_{\textbf{p} N}^c ({\bm \kappa}^{\prime} , {\bm \kappa}) + i ({\bm \sigma} \cdot \hat{{\bm n}}) \,
t_{\textbf{p} N}^{ls} ({\bm \kappa}^{\prime} , {\bm \kappa}) \, ,
\end{equation}
where $\hat{{\bm n}}$ is the unit vector orthogonal to the scattering plane and ${\bm \kappa}$ and ${\bm \kappa}^{\prime}$ are the initial and final relative
momenta of the two nucleons.
Inserting Eq.~(\ref{nntmatrix}) into Eq.~(\ref{opticalpotworkeq}) leads to the following spin structure of the OP:
\begin{equation} \label{uopt}
U_{\textbf{p}} ({\bm q} , {\bm K};E) = U_{\textbf{p}}^{c} ({\bm q} , {\bm K};E) + i ({\bm \sigma} \cdot \hat{{\bm n}}) \,
U_{\textbf{p}}^{ls} ({\bm q} , {\bm K};E) \, ,
\end{equation}
where $U_{\textbf{p}}^{c}$ and $U_{\textbf{p}}^{ls}$ represent the central and the spin-orbit parts of the potential, respectively.

The energy $E$ in Eq.~(\ref{opticalpotworkeq}) displays a dependence on the integration variable ${\bm P}$ and makes the calculation of the integral very complicated. In our calculations we assume the so-called fixed-beam energy approximation, which consists of setting $E$ at one-half the kinetic energy of the projectile in the laboratory frame, {\it i.e.}, $E = T_{\mathrm{lab}}/2$.

Once the optical potential is computed on the variables ${\bm q}$ and ${\bm K}$, it is then interpolated on the variables ${\bm k}$ and ${\bm k}^{\prime}$ to obtain $U_{\textbf{p}} ({\bm k}^{\prime} , {\bm k} ; E)$. This is the potential that we need as input for nucleon-nucleus scattering calculations.
In fact, we can use the basis $\ket{\Phi_A {\bm k}}$ to project Eq.~(\ref{elastictransition}) and obtain
\begin{equation}
T_{\mathrm{el}} ({\bm k}^{\prime} , {\bm k}) = U_{\textbf{p}} ({\bm k}^{\prime} , {\bm k}) + \int d {\bm k}^{\prime \prime} \frac{U_{\textbf{p}} ({\bm k}^{\prime} , {\bm k}^{\prime \prime}) T_{\mathrm{el}} ({\bm k}^{\prime \prime} , {\bm k})}{E - E (k^{\prime \prime}) + i \epsilon} \, .
\end{equation}
We see that to solve the previous equation we need as input the optical potential $U_{\textbf{p}} ({\bm k}^{\prime} , {\bm k} ; E)$, and from this solution we obtain the elastic nucleon-nucleus scattering amplitude.


\section{Three-body system}
\label{sec_three_body}

The three-body problem of the deuteron-nucleus scattering is described using the Alt, Grassberger, and Sandhas (AGS) equations  \cite{alt:67a}, with the practical realization of the method in the momentum-space framework presented in a number of previous works, e.g., \cite{deltuva:05a,deltuva:06b,deltuva:09a}.
In order to avoid confusion with the previous section, we use calligraphic symbols for the operators in the three-body (nucleus $A$, proton $p$, and neutron $n$) space. The  three-particle transition operators $\mcu_{ab}$ obey the coupled set of integral equations
\begin{subequations}  \label{eq:AGScpl}   
\begin{align}  
\mcu_{AA} = {}& \mct_p \mcg \mcu_{pA} + \mct_n \mcg \mcu_{nA} , \\
\mcu_{pA} = {}& \mcg^{-1} +  \mct_A \mcg \mcu_{AA} + \mct_n \mcg \mcu_{nA}, \\
\mcu_{nA} = {}& \mcg^{-1} +  \mct_A \mcg \mcu_{AA} + \mct_p \mcg \mcu_{pA}.
\end{align}
\end{subequations}
The odd-man-out notation is used, i.e., the subscripts label the spectator particle,
such that  initial state subscript $A$ indicates the initial configuration of a bound pair of nucleons and a free spectator nucleus $A$. $\mcg$ is the free resolvent for the relative motion of the three  considered particles, while 
\begin{equation}  \label{eq:ta}   
 \mct_a =   \mcv_a +  \mcv_a \mcg \mct_a
\end{equation}
are the two-body transition operators in the three-body space derived with the 
respective potentials $\mcv_a$. Here $\mcv_A$ is the proton-neutron potential, while
the neutron-nucleus potential $\mcv_p$  and proton-nucleus potential $\mcv_n$ are taken
from the previous section as defined in Eq.~(\ref{uopt}). Note that $\mcv_n$ is supplemented
by the screened Coulomb potential, with a subsequent application of the screening and renormalization method \cite{taylor:74a,semon:75a,alt:80a,deltuva:05a}. 

The on-shell elements of the transition operator
$\langle \phi_d \mbf{q}'_A| \mcu_{A A}  |\phi_d \mbf{q}_A \rangle$ are the deuteron-nucleus elastic scattering amplitudes, where the channel state $|\phi_d \mbf{q}_A \rangle$ is a product of the deuteron
bound state wave function $\phi_d$ and the plane wave with the relative deuteron-nucleus momentum
$\mbf{q}_A$.

The calculations proceed in the momentum-space partial-wave representation \cite{deltuva:05a,deltuva:06b,deltuva:09a}, implying that also the nucleon-nucleus potentials from the previous section have to be expanded correspondingly. Well-converged results are achieved by using partial waves with two-body orbital angular momentum up to 15 and  total three-body angular momentum up to 45.


\section{Results}
\label{sec_results}

In this section we present the results for nucleon-nucleus and deuteron-nucleus elastic scattering. Our calculations are based on $NN$ and three-nucleon ($3N$) forces derived within the chiral perturbation theory, which provides a successful framework where nucleons interact with each other through the exchange of pions and some contact term operators. Multiple terms contribute to the nuclear force and they are organized according to their importance in a power counting scheme. In our calculations, we adopted the $NN$ interaction developed by Entem \etal\ up to the fifth order (N$^4$LO) \cite{Entem:2017gor}, while in the three-nucleon sector we adopted the chiral interaction with local and nonlocal regularization developed by Navrátil up to the third order (N$^{2}$LO) \cite{Navratil:2007we,Navratil:2007zn,Soma2020lnl} with $c_D = -1.8$ and $c_E = -0.31$ \cite{Gysbers2019}. We used these interactions to calculate the $NN$ $t$ matrix (only $NN$ force) and the nuclear density consistently, to obtain a nucleon-nucleus optical potential according to Eq.~(\ref{opticalpotworkeq}).

The calculation of the nuclear densities has been performed with the {\it ab initio} no-core shell model (NCSM) method \cite{Navr_til_2009,Barrett:2013nh}, which is based on the expansion of the nuclear wave function in harmonic oscillator basis, and it is thus characterized by the harmonic oscillator frequency $\hbar \Omega$. The nuclear wave function is expanded including all the possible $N_{\mathrm{max}}$ nucleon excitations above the lowest energy configuration allowed by the Pauli principle. For NCSM calculations, the interaction is also renormalized using the similarity renormalization group (SRG) \cite{bogner_2007} technique, which evolves the interaction up to the desired resolution scale $\lambda_{\mathrm{SRG}}$, ensuring a faster convergence of the calculations in a finite model space. The densities for $^{12}$C and $^{16}$O have been obtained with $N_{\mathrm{max}} = 8$ and $\hbar \Omega = 18$ MeV, evolving the interaction up to $\lambda_{\mathrm{SRG}} = 1.8$ fm$^{-1}$.

\begin{figure}[t]
\begin{center}
\includegraphics[scale=0.86]{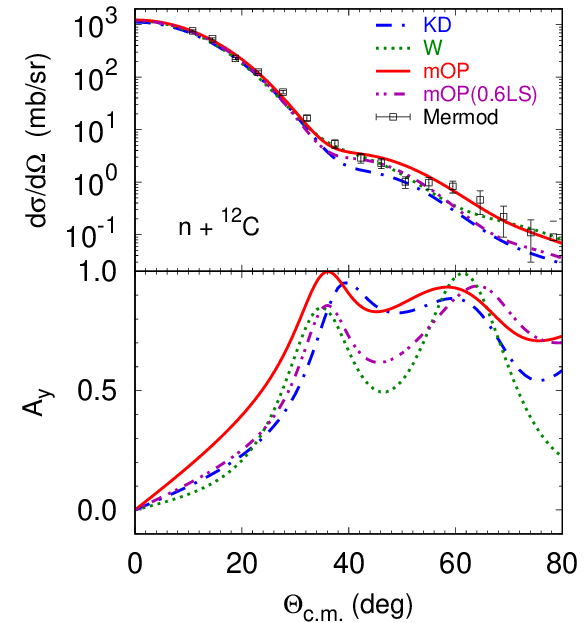}
\end{center}
\caption{\label{fig:nc} Differential cross section and analyzing power
for $n$ + $^{12}$C elastic scattering at 95 MeV neutron beam energy as functions of the c.m. scattering angle $\Theta_{\mathrm{c.m.}}$. 
Results obtained with phenomenological and microscopic optical potentials are compared with experimental data from  Ref.~\cite{PhysRevC.74.054002}.}    
\end{figure}

\begin{figure}[!]
\begin{center}
\includegraphics[scale=0.86]{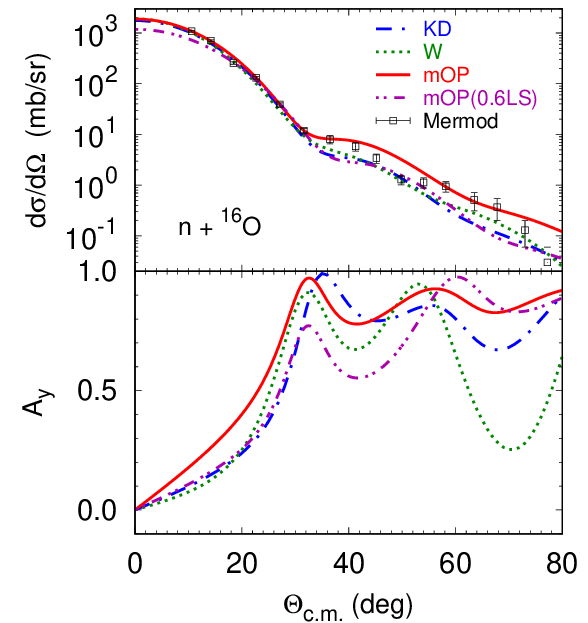}
\end{center}
\caption{\label{fig:no}
Differential cross section and analyzing power
for $n$ + $^{16}$O elastic scattering at 95 MeV neutron beam energy as functions of the c.m. scattering angle $\Theta_{\mathrm{c.m.}}$. 
Results obtained with phenomenological and microscopic optical potentials are compared with 
experimental data from Ref.~\cite{PhysRevC.74.054002}.}    
\end{figure}

\begin{figure}[!]
\begin{center}
\includegraphics[scale=0.86]{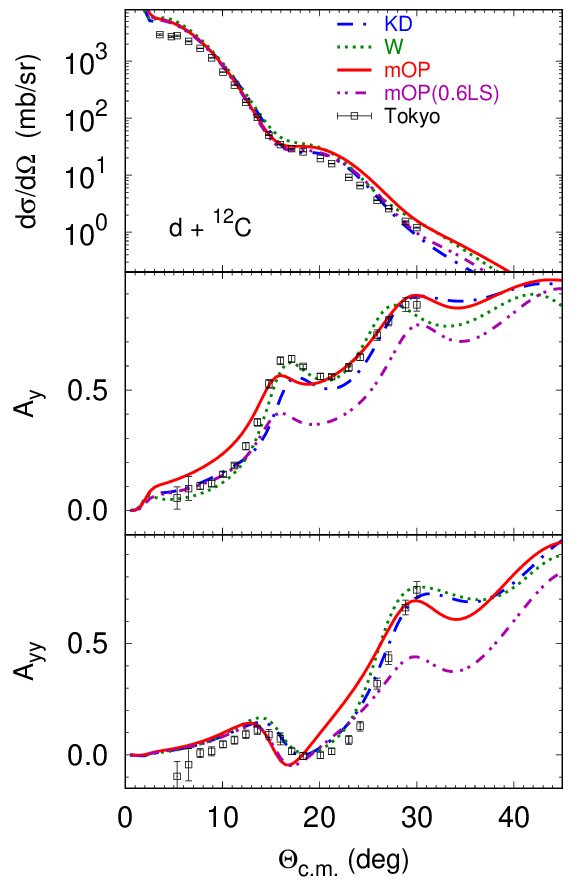}
\end{center}
\caption{\label{fig:dc} Differential cross section and deuteron analyzing powers
for $d$ + $^{12}$C elastic scattering at 200 MeV deuteron beam energy as functions of the c.m. scattering angle $\Theta_{\mathrm{c.m.}}$. 
Results obtained with phenomenological and microscopic optical potentials are compared with experimental data from  Ref.~\cite{PhysRevC.70.034318}.}    
\end{figure}

\begin{figure}[!]
\begin{center}
\includegraphics[scale=0.86]{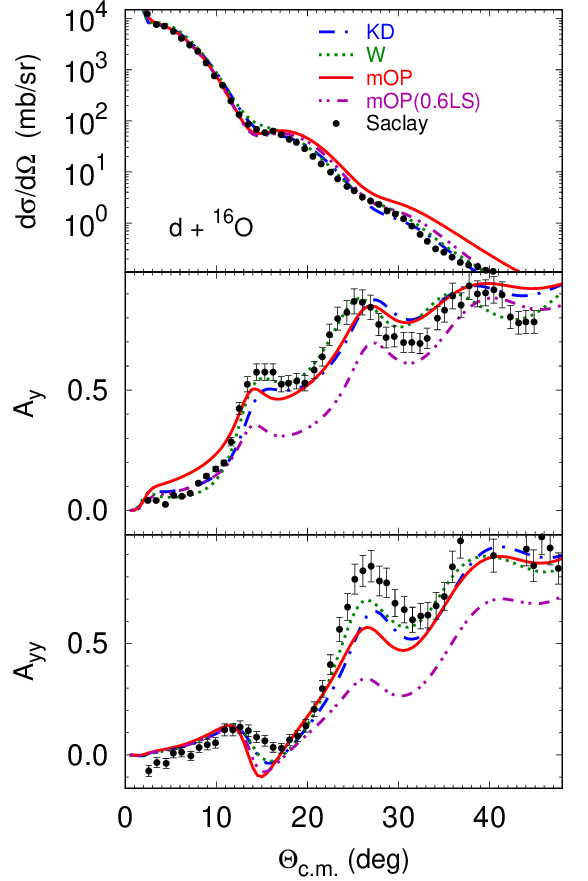}
\end{center}
\caption{\label{fig:do} Differential cross section and deuteron analyzing powers
for $d$ + $^{16}$O elastic scattering at 200 MeV deuteron beam energy as functions of the c.m. scattering angle $\Theta_{\mathrm{c.m.}}$. 
Results obtained with phenomenological and microscopic optical potentials are compared with experimental data from  Ref.~\cite{VANSEN1987717}.}    
\end{figure}

Since the $NA$ optical potential is the fundamental input of the AGS equations for deuteron calculations, as a first step we performed some calculations for neutron elastic scattering off $^{12}$C and $^{16}$O to establish the performance of the OP in the two-body sector. The results for the differential cross sections and analyzing powers were computed with our microscopic OP (mOP in figures) at 95 MeV, and are displayed in Figs.~\ref{fig:nc} and \ref{fig:no}. In the same figures we also show the results obtained with the phenomenological optical potentials of Koning-Delaroche (KD) \cite{koning} and Weppner \etal\ (W) \cite{weppner:op}, which we also employed in the deuteron calculations and we used for comparison.
Note that the KD potential is fitted to nuclei with $A\geq 24$, but provides a reasonable description also for lighter nuclei and therefore is often used in their studies.
{Recently, a KD version with uncertainty quantification was developed \cite{KDUQ}. The uncertainty bands shown in Ref.~\cite{KDUQ}               
are comparable to KD-W differences shown in Figs.~\ref{fig:nc}--\ref{fig:no}, justifying the use of KD and W for a rough estimation of phenomenological OP uncertainties.
}
The energy of 95 MeV has been chosen since it is the closest to 100 MeV for which experimental data is available. In fact, the calculations for deuteron elastic scattering
have been performed at a deuteron incident energy of 200 MeV in the laboratory frame, rendering the nucleon-nucleus optical potentials at 100 MeV the most reasonable choice.

For $n$ + $^{12}$C, mOP gives a good description of the experimental data over the whole angular range for which data is available.
A similar result is also achieved by the W potential that differs from the microscopic one only in the range between 40 and 60 degrees. The KD potential gives a
good description of the data up to the first bend, and after that, it tends to underestimate the data. A larger difference is instead seen in the results for the analyzing
power $A_y$. Unfortunately, no experimental data exists for $A_y$ at this energy, so it is difficult to discriminate between the potentials, but in general we see that all three potentials have the same shape with two maxima around 35 and 60 deg and one minimum at about 45 deg. However, we can see from Fig.~\ref{fig:nc} that
KD and W potentials give a very similar result up to $\sim~30$ deg, while W potential displays a more pronounced minimum than KD. On the contrary, mOP
has a general shape closer to KD, but at scattering angles less than 30 degrees it gives a larger $A_y$. This might indicate that at low momentum transfer (longer range) the spin-orbit force of the mOP is somewhat too strong. Out of curiosity, we performed calculations with the reduced strength of the spin-orbit force, and observed that small-angle $A_y$ results indeed approach those of the phenomenological potentials. As an example we show the predictions obtained with the spin-orbit force 
multiplied by the factor 0.6, labeled mOP(0.6LS) in the figures. Notably, the differential cross section is also decreased after the bend.

Similar results are found for $n$ + $^{16}$O, as displayed in Fig.~\ref{fig:no}. Perhaps, the most noticeable difference is that KD and W potentials give closer results for the cross section at large scattering angles than those obtained for the carbon case.

{
The convergence of the nonlocal density matrices with respect to the model-space size and oscillator frequency has not been systematically assessed in the present work. Nevertheless, the neutron-nucleus elastic-scattering calculations presented above provide a practical assessment of the resulting optical potentials. The calculated differential cross sections with mOP reproduce the position of the experimental diffraction minimum for both $^{12}$C and $^{16}$O. For $^{12}$C, good agreement with the experimental data is also obtained at larger scattering angles, whereas for $^{16}$O the calculated cross section somewhat overestimates the data. These results indicate that the optical potentials constructed using the present density matrices capture important features of the nuclear structure relevant to the scattering observables considered.}

In Figs.~\ref{fig:dc} and \ref{fig:do} we present the results of deuteron elastic scattering off $^{12}$C and $^{16}$O, performed at 200 MeV deuteron kinetic energy in the laboratory frame. We display results for the differential cross section, the deuteron vector analyzing power $A_y$, and the tensor analyzing power $A_{yy}$, compared to the
available experimental data. The differences between the potentials, seen in two-body results in Figs.~\ref{fig:nc} and \ref{fig:no}, to some extent are translated also into three-body observables. The bend in the nucleon-nucleus  differential cross section around 30--35 deg in the deuteron-nucleus system is shifted to about 15 deg. At forward angles all predictions are very close, but after the bend the mOP cross sections are higher than those obtained with phenomenological models, especially KD. While in the two-body sector the mOP seems to give results closer to the experimental data, the deuteron-nucleus data in that regime are closer to the results obtained with KD and W potentials. Another clear difference between mOP and phenomenological models is seen in $A_y$ at forward angles below the first maximum, that corresponds to the bend in the differential cross section. As in the two-body case, the vector analyzing power predicted by mOP is higher, probably implying a stronger spin-orbit force.
The experimental data agree best with the predictions of the W model. In the tensor analyzing power $A_{yy}$ the differences of mOP versus KD and W show up mostly in the regime between the first minimum and second maximum. The experimental data prefers KD and W predictions, though discrepancies remain around the extrema in the case of $^{16}$O. At forward angles all three models coincide but differ from the data that does not seem to show the tendency to vanish at zero angle, as imposed by the symmetry of the interaction.

Reducing the strength of the spin-orbit force improves the $A_y$ at small angles, bringing the results closer to those obtained with the phenomenological models.
However, due to the reduced spin-orbit strength, data at $\Theta_{\mathrm{c.m.}}>15$ deg is underestimated, as shown in Fig.~\ref{fig:dc} for $d$ + $^{12}$C. In the differential cross section and $A_{yy}$ this change shows up at $\Theta_{\mathrm{c.m.}}>20$ deg, improving the former but increasing the discrepancy for the latter.
Similar results are obtained for the $d$ + $^{16}$O case, as shown in Fig.~\ref{fig:do}.
These observations indicate that the spin-orbit component of the present mOP needs corrections. A possible improvement could be obtained including the second-order term of the spectator expansion in the calculation of the optical potential. An inclusion of this term was investigated in Ref.~\cite{Crespo:1992zz}, and more recently used in pion-nucleus elastic scattering \cite{kjwf-gfnm}, and it seems to lead to a significant reduction in the nucleon-nucleus absorption, particularly in the lower partial waves.

{Hlophe \etal\ \cite{hlophe:23a} derived microscopic low-energy  nucleon-$\alpha$ potentials using the no-core shell model with the resonating group method
(NCSM/RGM). Observed differences between the three-body Faddeev and six-body NCSM/RGM results for the deuteron-$\alpha$ scattering led to the conclusion
that a three-body $n$-$p$-$\alpha$ force is needed. The study of Ref.~\cite{hlophe:23a} was, however, performed below the deuteron breakup
threshold, an energy regime with resonant states that are  sensitive to the  interaction model. Thus, the conclusion of Ref.~\cite{hlophe:23a} is
 not expected to be relevant at higher energies considered in our work. This conjecture is supported also by the study of the deuteron-$\alpha$ scattering
in Ref.~\cite{deltuva:06b}, where a weaker sensitivity to the potential model was found around 20 MeV as compared to the threshold region.
}


\section{Conclusions}
\label{sec_conclusions}

In the present work we used the framework of the multiple scattering theory, truncated at the first order of the spectator expansion, to compute a microscopic optical potential for nucleon-nucleus elastic scattering. Assuming the impulse approximation, the optical potential is obtained as a folding integral of the off-shell $NN$ $t$ matrix and the one-body nonlocal density of the target nucleus, that is computed with the NCSM method. To maintain consistency in our calculations, the $t$ matrix and the nonlocal density were computed with the same $NN$ chiral interaction developed up to the fifth order in the chiral perturbation scheme, while the calculation of the density was also supplied with the $3N$ interaction. The $NN$ and $3N$ interactions are the only inputs of our calculations, that are completely free from phenomenology.

The computational framework used to develop the optical potential has been already investigated in a series of previous articles. However, the purpose of this work was to use this potential as input for the AGS equations to study deuteron elastic scattering off $^{12}$C and $^{16}$O and use it as an additional nontrivial test for the microscopic OP.

Before applying the potential in the AGS equations, we first performed preliminary calculations for neutron elastic scattering off $^{12}$C and $^{16}$O at 95 MeV, and compared the results with those obtained using some phenomenological models. This was used to understand how well the OP performs in the two-body sector. The developed microscopic OP accounts for the $NA$ experimental differential cross section data quite well. At small angles, it agrees very well with phenomenological potentials, while at higher angles it predicts slightly larger cross sections. In the nucleon analyzing power the differences show up already at forward angles, with mOP predictions being larger. 

For the study of the deuteron-nucleus elastic scattering at 200 MeV beam energy, the nucleon-nucleus optical potential used in AGS equations was computed at 100 MeV.
Similar differences between potentials appear also in three-body observables. In general, mOP is able to reproduce the general shape of the data fairly well, however, above 15 deg scattering angle the differential cross section becomes larger and overestimates the data, while for the deuteron vector analyzing power the data is overestimated at small angles. In those kinematic regimes the predictions using phenomenological optical potentials are closer to the experimental data.
A possible reason for this behavior could be attributed to the strength of the spin-orbit term. Out of curiosity, we manually reduced the strength by a factor 0.6, and found out that the differential cross section at large scattering angles becomes closer to those obtained with phenomenological potentials, and a similar behavior is obtained at small scattering angles for the $A_y$. Of course, such a reduction has a sizable effect for both $A_y$ and $A_{yy}$ at large scattering angles.

A possible improvement of the microscopic approach could be obtained including the second-order term of the spectator expansion. At energies around 100 MeV this should reduce the absorption by a few percent and modify the spin-orbit term to obtain results closer to the phenomenological ones already in the nucleon-nucleus sector.


\begin{acknowledgments}

The authors are grateful to P. Navr\'atil and M. Gennari for providing the NCSM densities of $^{12}$C and $^{16}$O.
This work used the DiRAC Data Intensive service (DIaL3) at the University of Leicester, managed by the University of Leicester Research Computing Service on
behalf of the STFC DiRAC HPC Facility. The DiRAC service at Leicester was funded by BEIS, UKRI, and STFC capital funding and STFC operations
grants. DiRAC is part of the UKRI Digital Research Infrastructure. This work used the DiRAC Complexity system, operated by the University of Leicester IT Services,
which forms part of the STFC DiRAC HPC Facility. This equipment is funded by BIS National E-Infrastructure capital (Grant No. ST/K000373/1) and STFC
DiRAC Operations (Grant No. ST/K0003259/1). DiRAC is part of the National e-Infrastructure.
A part of the computations was performed using the infrastructure of the Lithuanian Particle Physics Consortium in the framework of Agreement No. VS-13 of Vilnius University with the Research Council of Lithuania (LMTLT).
\end{acknowledgments}

\section*{Data availability}
There are no publicly available research data or software supporting this paper. Requests for further information or data should be sent to the authors.

\section*{Conflicts of interest}
Authors declare no conflict of interest.

%

\end{document}